**Article**

# Effective climate simulations underpin AI-based ENSO prediction

Jianan Wei[1,2#], Yipeng Chen[3#], Chenxi Yu[1,2], Wen Xu[3], Yi Yang[1,2],
Xianyao Chen[3*], Wenguan Wang[1,2*]

*1 State Key Lab of Brain-Machine Intelligence, Zhejiang University, Hangzhou, China.*

*2 College of Artificial Intelligence, Zhejiang University, Hangzhou, China.*

*3 Frontier Science Center for Deep Ocean Multispheres and Earth System (FDOMES) and Physical Oceanography Laboratory, Ocean University of China, Qingdao, China.*

[*]Corresponding authors: Wenguan Wang, email: wenguanwang.ai@gmail.com; Xianyao Chen, email: chenxy@ouc.edu.cn

[#]These authors contributed equally: Jianan Wei, Yipeng Chen

# Abstract

Artificial intelligence models for climate prediction increasingly rely on large archives of climate simulations, implicitly assuming that more training data yield better forecasts. Yet archive size alone does not determine how much forecast-relevant information can be transferred to the observed climate system. Here, we address this problem for El Niño–Southern Oscillation (ENSO) prediction by developing an observation-constrained framework that attributes forecast-relevant knowledge to individual climate simulations. Applied to a 21-simulation multi-model archive, the framework reveals a highly uneven distribution of predictive knowledge. Neural networks trained using only the three highest-contribution simulations can recover the forecast skill of the full archive, including at long lead times across the boreal spring predictability barrier. In contrast, equally sized low-contribution subsets perform substantially worse, and removing these three simulations causes a loss of long-lead skill that cannot be recovered by training on the remaining 18. Independent physical diagnostics show that the emerged simulations more coherently preserve the progression from upper-ocean heat precursors to subsequent surface ENSO development. These results show that archive expansion improves climate prediction not simply by adding samples, but by increasing the coverage of effective and transferable predictive knowledge. They provide a basis for designing climate-AI training datasets around information content and dynamical fidelity rather than data volume alone.

# Introduction

Observations provide the only direct record of how the real climate system evolves. Yet for many climate phenomena, the observational record contains too few realizations to support data-intensive prediction. Artificial intelligence (AI) models therefore increasingly learn from long reanalysis records and climate model simulations, which greatly expand the number of available samples[1–4]. Rare, high-impact events expose both the value and the risk of this strategy. Large simulation ensembles can generate events that have not yet occurred in the observational record[5,6]. However, the processes controlling these events and their spatial structures may not be represented accurately in simulations. State-of-the-art AI forecasts can accordingly reproduce the large-scale evolution of high-impact systems while underestimating peak intensity, sharp spatial gradients or fine-scale structure[7]. A larger archive may therefore improve prediction in two distinct ways: by increasing the number of training samples, or by increasing the chance of including simulations that preserve effective predictive knowledge from the real system. Distinguishing these two effects is fundamental to understanding how AI acquires climate predictability from imperfect simulated data.

This ambiguity extends beyond rare extremes. The El Niño–Southern Oscillation (ENSO) provides a distinct and tractable test of the same problem. ENSO is a recurrent coupled climate mode with clear seasonal and lead time dependence in its predictability. However, the observational record contains only a limited number of events, and these events differ substantially in amplitude, spatial pattern, seasonal evolution and phase transition[8–10]. ENSO predictability arises from coupled ocean–atmosphere feedbacks, seasonal phase locking and the slow evolution of upper ocean heat content[11–14]. Decades of dynamical forecasting, from early coupled-model experiments to real-time and multi-model systems, have demonstrated useful ENSO skill at seasonal-to-interannual lead times[15–19]. These studies also show that long-lead skill depends on initial conditions and on precursor information beyond the equatorial Pacific, including the Western Hemisphere warm pool[16,20]. Forecast skill has nevertheless historically declined when predictions cross boreal spring, producing the spring predictability barrier (SPB)[21–26]. Recent AI systems trained on large multi-model simulation archives retain useful skill across this barrier and at lead times beyond one year[1,27–31]. The expansion of simulated ENSO samples is widely regarded as an important basis for this progress[1]. It remains unclear, however, whether larger archives improve prediction through sample size itself, or because they are more likely to contain simulations that preserve effective knowledge about ENSO dynamics in the real climate system.

Climate simulations are not interchangeable realizations of a common dynamical system. Climate models differ substantially in their representation of ENSO amplitude, seasonal phase locking, ocean–atmosphere feedbacks, convection, upper ocean heat content and phase transition[10,32–35]. These simulations are nevertheless commonly pooled into a single training archive. This practice assumes that adding more simulated events also provides more useful information, despite the dynamical inconsistencies among models. Yet additional simulations can introduce biased or weakly relevant relationships alongside useful ones. More events do not necessarily mean more effective information. A larger archive can therefore expand the training sample without producing a proportional increase in the information available for prediction of the observed system. Its predictive value may depend less on archive size than on how much effective knowledge can be transferred to the real prediction task.

Existing approaches to explainable climate AI cannot resolve this distinction. Most studies ask how a trained model makes its predictions. They identify influential regions, variables, lead times or physical processes[14,29,30,36–38]. Such predictor attribution can reveal whether a model uses physically plausible signals, but it does not show where the model acquired those signals. Training data attribution addresses a different question: which parts of the training archive enable the model to learn forecast-relevant relationships? In machine learning, data valuation and influence methods estimate how individual training examples affect model behaviour[39,40]. Climate prediction imposes an additional requirement. Effective training data must not only influence model optimization; they must also preserve predictive relationships that transfer from simulations to the real climate system. Separating the effects of sample size and effective information therefore requires observation-constrained attribution of the training archive itself.

Here we test whether AI prediction of ENSO depends primarily on archive size or on the effective information contained within the archive. We develop an observation-constrained training data attribution framework to quantify the contribution of each of 21 Coupled Model Intercomparison Project Phase 5 (CMIP5) simulations to prediction in the observed climate system. We then retrain the forecast model using selected, excluded and randomly sampled subsets. A few effective simulations recover most of the prediction skill obtained from the full archive. By contrast, substantially larger subsets cannot compensate for the loss of these simulations. Independent physical diagnostics show that the effective simulations also preserve more coherent upper ocean precursors, equatorial Pacific adjustment and ENSO phase transition signals. Within this 21-simulation archive, these results show that predictive value does not arise from sample size alone. It depends on the effective and transferable knowledge contained in a small fraction of the archive.

# Results

## Prediction skill is concentrated in a few effective simulations

Forecast-relevant knowledge is distributed highly unevenly across the CMIP5 training archive. We train a convolutional neural network using sea surface temperature anomalies (SST) and vertically averaged ocean temperature anomalies in the upper 300 m (T300) from 21 CMIP5 simulations, with the Niño3.4 index as the prediction target (see Methods). The forecast skill achieved by the network trained on the full archive serves as the benchmark for evaluating the subset-trained networks. To quantify the contribution of each simulation, we compare the training gradient generated by that simulation with an observation-constrained validation gradient derived from the Global Ocean Data Assimilation System (GODAS) (see Methods). This ranking does not measure the overall realism or independent forecast performance of each climate model. Instead, it measures how strongly each simulation supports the training direction required for ENSO prediction in the observed climate system.

Most of this benchmark skill can be recovered by a network trained on only three simulations. The forecast skill of the network trained on the three highest-contribution simulations, corresponding to BCC-CSM1.1-m, CCSM4 and CSIRO-Mk3-6-0, respectively, closely follows the full archive across forecast lead times (Fig. 1a, referred to as Group 1). By contrast, the equally sized low-contribution subset, comprising CMCC-CM, HadCM3 and MRI-CGCM3 (referred to as Group 2)[45,47], achieves substantially lower forecast skill. The same contrast appears in the season–lead skill patterns. The network trained on the high-contribution subset reproduces the broad structure of the full archive, including high correlations at short leads and useful skill for target seasons whose forecasts cross boreal spring (Fig. 1b, c). The low-contribution subset loses skill much earlier and shows widespread reductions across target seasons and lead times (Fig. 1d). These contrasts remain stable across repeated training experiments. The cumulative skill retained by the First1–First3 subsets and the corresponding target-season results are shown in Extended Data Figs. 1 and 2. Importantly, the high- and low-contribution groups do not represent a ranking of how well individual climate models simulate ENSO. They instead distinguish simulation subsets according to how broadly their combined information covers the effective ENSO dynamics relevant to prediction in the observed climate system.

The concentration of skill is particularly evident for May–July (MJJ), June–August (JJA) and July–September (JAS), which provide informative cases for evaluating forecasts that cross the SPB. Between approximately 6- and 15-month lead, the high-contribution subset remains close to the full archive and slightly exceeds it at several lead times (Fig. 1e–g). The low-contribution subset declines much more rapidly and crosses the correlation threshold of 0.5 earlier. Averaged over MJJ, JJA and JAS at lead times of 12–23 months, the correlation skill is 0.387 for the high-contribution subset, compared with 0.378 for the full archive and 0.216 for the low-contribution subset. The uncertainty estimated from repeated training indicates no robust loss of skill when the full archive is reduced to the three high-contribution simulations. The low-contribution subset remains clearly separated from both.

Because the high- and low-contribution subsets contain the same number of simulations and use the same network, training procedure and observational evaluation, their skill difference cannot be explained by model count alone. The distinction lies in the information supplied by the simulations. A network trained on three of the 21 simulations retains nearly all of the prediction skill of the full archive at long lead times, whereas three equally sized simulations retain only a small fraction of that skill. ENSO prediction therefore depends disproportionately on a small, information-rich part of the training archive. This result establishes where effective information is concentrated. We next examine what physical knowledge these simulations preserve.

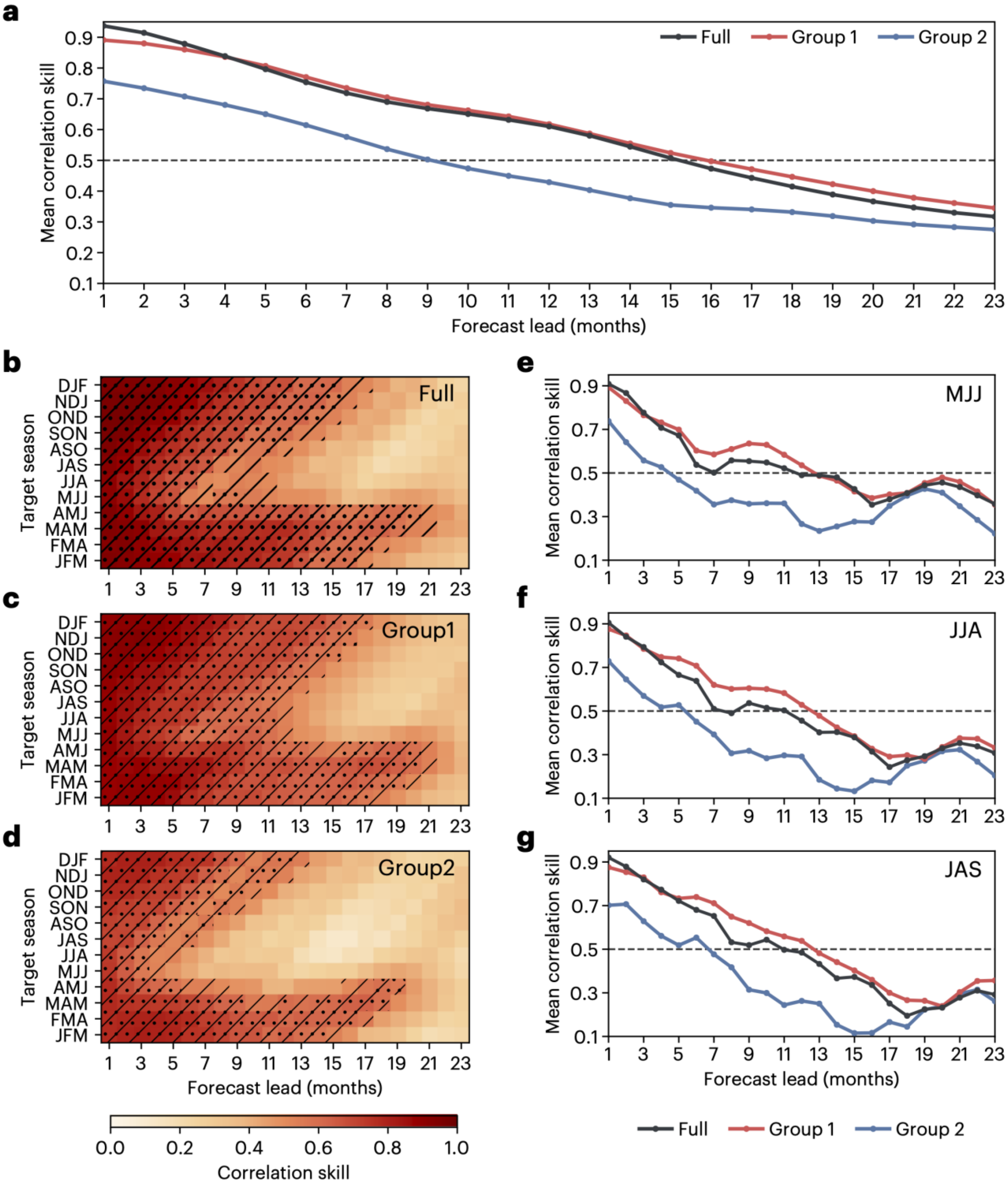

**Fig. 1 | Prediction skill is concentrated in a few effective simulations. a,** Mean correlation skill across target seasons as a function of forecast lead for the full 21-simulation archive, the three high-contribution simulations (Group 1: BCC-CSM1.1-m, CCSM4 and CSIRO-Mk3-6-0) and the three low-contribution simulations (Group 2: CMCC-CM, HadCM3 and MRI-CGCM3). **b–d,** Correlation skill by target season and forecast lead for the full archive **(b)**, Group 1 **(c)** and Group 2 **(d)**. **e–g,** Correlation skill for the MJJ **(e)**,

JJA **(f)** and JAS **(g)** target seasons. The dashed horizontal line in a and **e–g** marks a correlation of 0.5; diagonal hatching in **b–d** marks skill above 0.5, and stippling marks correlations with $p < 0.001$.

## Effective simulations retain transferable ENSO signals

The observation-constrained attribution identifies simulations whose training information contributes most strongly to ENSO prediction in the observed climate system. We next examine the dynamical characteristics that distinguish these simulations. Lagged regressions of SST and T300 onto the target Niño3.4 index are compared between the high- and low-contribution groups (see Methods). These physical diagnostics are not included in the attribution objective and therefore provide complementary evidence for interpreting the selected simulations. We use MJJ as the representative target season because its forecasts cross boreal spring and are particularly sensitive to the SPB. Corresponding results for JJA, JAS and December–February (DJF) are shown in Extended Data Figs. 3–5.

The high-contribution simulations retain a clear transition from subsurface ocean memory to surface ENSO development. At long lead times, T300 emerges over the western to central equatorial Pacific. As the target season approaches, these signals extend eastward along the equatorial Pacific and become increasingly connected to the central and eastern basin. The surface response develops later. SST signals strengthen over the central-eastern equatorial Pacific and progressively evolve towards the target Niño3.4 state (Fig. 2a, c). This sequence is not simply the persistence of pre-existing SST signals. It represents an ENSO-like phase transition in which upper ocean heat content provides memory at long lead times before the surface signal develops. A similar subsurface-to-surface evolution appears for the JJA and JAS target seasons (Extended Data Figs. 3 and 4). These patterns are consistent with recharge–discharge dynamics and equatorial ocean adjustment[12,13]. The extended JJA and JAS figures show the same six-panel comparison of high- and low-contribution SST and T300 regressions and their differences.

The low-contribution simulations do not retain the same continuous evolution. Their T300 signals are weaker and more fragmented across longitude and lead time. Subsurface signals over the western and central Pacific do not form a coherent pathway towards the target season, and the subsequent SST response is less organized over the central-eastern equatorial Pacific (Fig. 2b, d). The same contrast recurs for JJA and JAS, where the connection between the T300 signal at long lead times and the later SST response is clearer in the high-contribution group (Extended Data Figs. 3 and 4). DJF also shows a more organized SST and T300 evolution in the high-contribution simulations (Extended Data Fig. 5). Thus, the high-contribution group consistently retains a clearer subsurface-to-surface evolution across target seasons. The strongest signal occurs at somewhat different longitudes and lead times among seasons, consistent with the seasonal phase locking of ENSO. The DJF extended figure provides the corresponding seasonal comparison.

The group differences identify the regions and lead times at which this transferable information is most clearly expressed. For MJJ, the largest contrasts occur along the equatorial Pacific, around the Maritime Continent and over the western to central Pacific (Fig. 2e, f). T300 differences emphasize the subsurface precursor region at long lead times, whereas SST differences highlight the later central-eastern Pacific response. Comparable structures appear for JJA and JAS. Their T300 differences are concentrated mainly over the western to central Pacific at medium and long leads, while their SST differences are most pronounced over the central and eastern equatorial Pacific (Extended Data Figs. 3 and 4). The DJF differences occur at somewhat different longitudes and lead times but remain organized within the Indo-Pacific and equatorial Pacific sector. The attribution ranking therefore distinguishes simulations not only by signal strength, but by whether they preserve the temporal linkage between oceanic preconditioning and the subsequent ENSO phase transition.

Bjerknes feedback diagnostics provide complementary process evidence (see Methods). A complete feedback decomposition can be calculated only for simulations that provide all required ocean and atmosphere variables. Within this subset, several high-contribution simulations show thermocline-related feedback terms closer to reanalysis estimates, particularly for the response of thermocline tilt to wind stress (Extended Data Fig. 6). This agreement supports the interpretation that these simulations better represent the coupled pathway linking subsurface adjustment to surface ENSO growth. Taken together, the attribution results, lagged regressions and available feedback diagnostics form a consistent evidence chain. The attribution framework identifies the simulations that contribute most strongly to prediction in the observed system, while the physical analyses show that these simulations retain more coherent upper ocean memory, equatorial adjustment and ENSO phase transition signals.

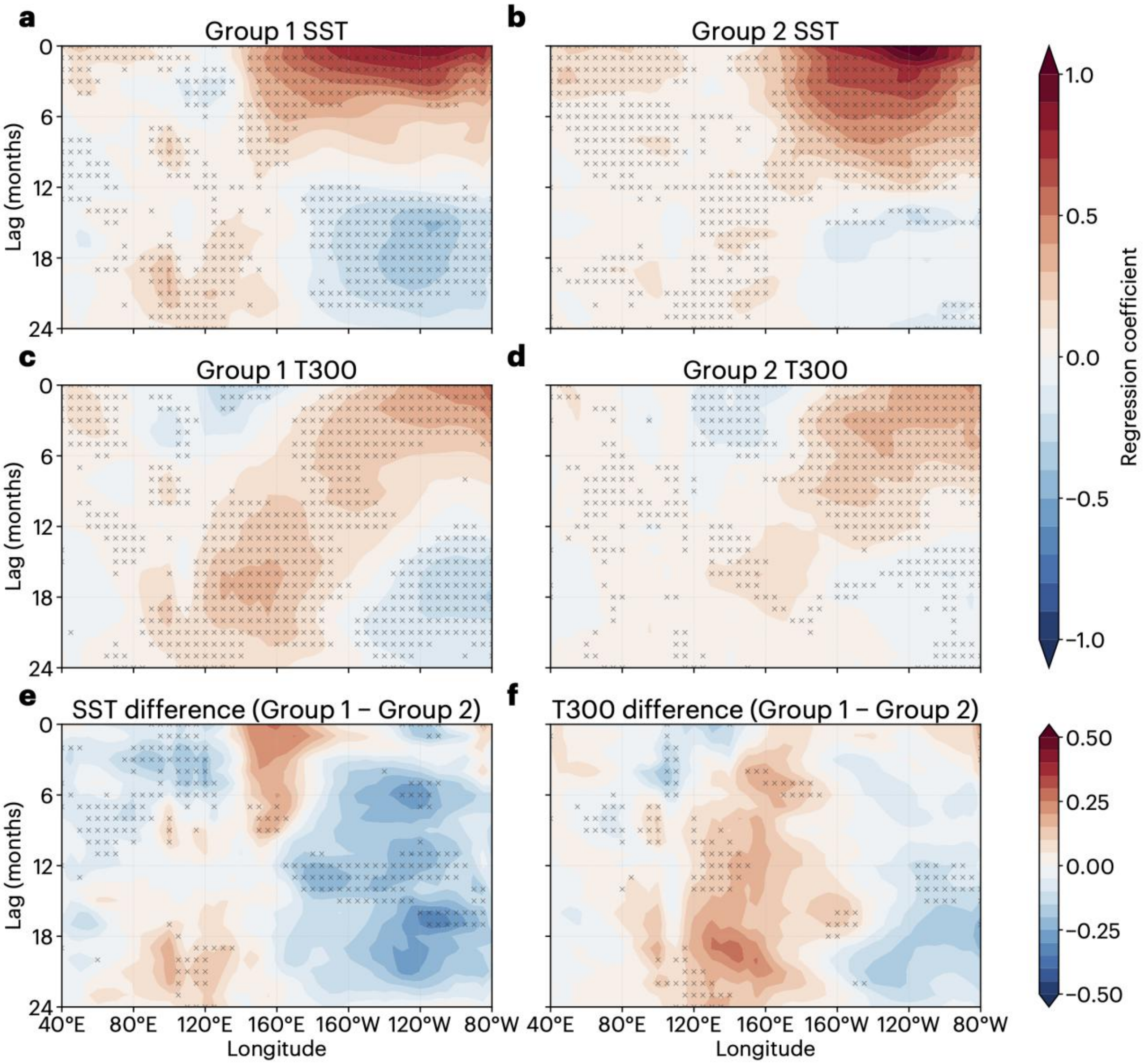

**Fig. 2 | Effective simulations retain a coherent subsurface-to-surface ENSO evolution for the MJJ target season. a–d,** Lagged regressions of SST **(a, b)** and T300 **(c, d)** onto the target Niño3.4 index for the three high-contribution simulations (Group 1; **a, c**) and the three low-contribution simulations (Group 2; **b, d**). **e, f,** Differences between Group 1 and Group 2 for SST **(e)** and T300 **(f)**. Positive lag denotes the number of months before the MJJ target season. Black crosses denote regression coefficients with $p < 0.05$.

## Archive expansion helps only when it adds effective information

The physical diagnostics show that the high-contribution simulations preserve more coherent ENSO evolution, but they leave an important question unresolved. Can the information supplied by these simulations be recovered simply by adding more climate model data, or does archive expansion improve prediction only when it introduces complementary effective information? We address this question using ranked and randomly sampled training subsets. The ranked experiments include First3, First4 and First5, together with Last18, which retains the entire archive except the three highest-contribution simulations (see Methods). The random experiments contain three, six or nine simulations. Each forecast network is trained from scratch using the same architecture and optimization procedure.

Adding lower-ranked simulations does not produce a systematic improvement beyond First3. For forecast skill averaged across the MJJ, JJA and JAS target seasons, the network trained on First3 achieves the highest or near-highest correlation across many medium and long lead times (Fig. 3a). First4 and First5 contain more simulations and substantially more training samples, but neither provides a consistent gain. The contrast with Last18 is more revealing. Although Last18 contains most of the original archive, its prediction skill remains below First3 over much of the forecast range, particularly after forecasts cross boreal spring. The same relationship is evident in the mean over all target seasons (Fig. 3b). Thus, the information lost by removing the three highest-contribution simulations is not recovered by the much larger volume of data supplied by the remaining 18 simulations. The target-season-specific ranked-subset results show the same ordering (Extended Data Fig. 7).

Random subsets provide an independent test of whether the First3 result can arise from arbitrary sampling. Random3 performs substantially worse than First3 for the summer target mean and across most individual target seasons (Fig. 3c; Extended Data Fig. 8). Increasing the random subset to six or nine simulations improves prediction, indicating that additional samples can provide useful information. The improvement is not sufficient, however, to consistently match First3 at the medium and long lead times most relevant to prediction across the SPB. A similar ordering occurs for the mean over all target seasons (Fig. 3d). Across-run variability from repeated training indicates that the persistent advantage of First3 is not explained by a particular network initialization or random subset realization.

These experiments support an interpretation based on effective information coverage. The predictive relationships operating in the observed climate system can be viewed conceptually as an information set that is only partly represented by any individual climate simulation. Combining simulations is useful when their information is complementary and expands the portion of this set available to the AI model. By contrast, repeatedly sampling similar relationships increases data volume and redundancy but adds little new effective information. This distinction explains why Random6 and Random9 improve on Random3, while First4 and First5 provide little systematic gain and Last18 cannot replace First3. Archive size is therefore not irrelevant, but its benefit depends on the additional coverage it provides. For the present ENSO prediction task, a valuable multi-model training archive is therefore not necessarily the largest one, but one that more completely covers the effective and transferable information required for prediction in the observed climate system.

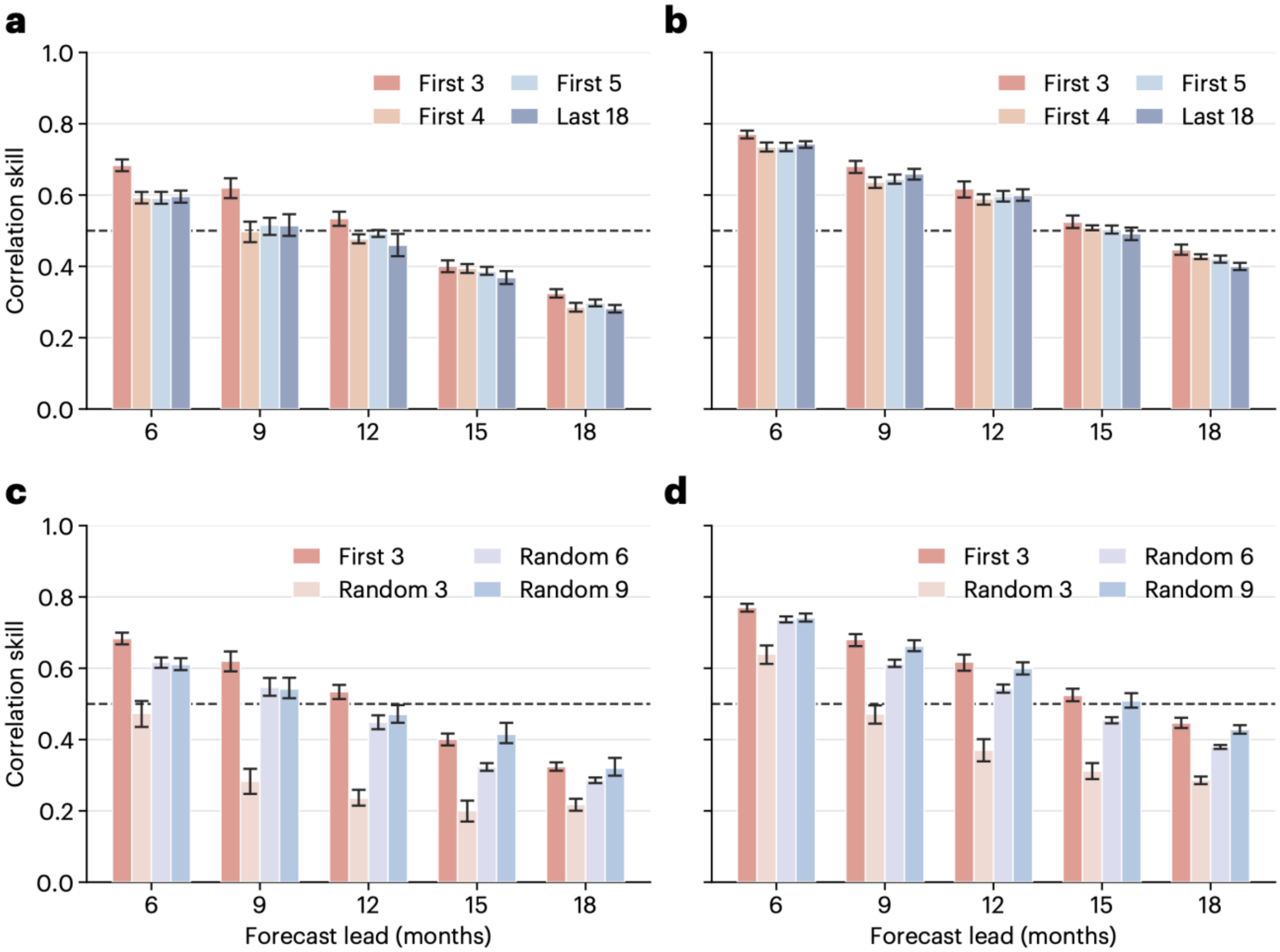

**Fig. 3 | Archive expansion improves prediction only when it adds effective information. a, b,** Correlation skill at 6, 9, 12, 15 and 18 months lead for the ranked First3, First4, First5 and Last18 subsets, averaged over MJJ, JJA and JAS **(a)** and over all target seasons **(b)**. **c, d,** Corresponding comparison of First3 with Random3, Random6 and Random9 for the MJJ–JJA–JAS mean **(c)** and the all-season mean **(d)**. Bars show mean skill, and error bars summarize variability across repeated training experiments. The dashed horizontal line marks a correlation of 0.5.

## Discussion

Our results show that the value of a climate simulation archive for AI prediction is not determined by its size alone. Long-lead ENSO skill is distributed highly unevenly across the 21 CMIP5 simulations. A network trained on the three high-contribution simulations recovers most of the skill of the full archive, whereas an equally sized low-contribution subset performs substantially worse. A network trained on the remaining 18 simulations does not recover the lost skill when the First3 are removed. This asymmetry is difficult to reconcile with a simple sample-size explanation. Instead, it supports the interpretation that much of the predictive value of the archive is concentrated in a small fraction of simulations that provide effective knowledge for ENSO prediction in the observed climate system.

These findings support an interpretation based on the coverage of effective predictive information. The predictive relationships operating in the observed climate system can be viewed conceptually as an information set, of which each climate simulation represents only a subset. Combining simulations is valuable when the relationships they provide are complementary and expand the information available to the AI model. By contrast, repeated representations of similar relationships mainly increase sample volume and redundancy. They do not produce a comparable increase in effective information. In the present case, this information has a recognizable dynamical basis. The high-contribution simulations more clearly preserve the evolution from upper ocean memory and equatorial adjustment to the subsequent surface phase transition of ENSO, rather than relying only on persistence of the initial SST state. The available Bjerknes feedback estimates provide complementary evidence for this coupled pathway[11–13]. The advantage of the emerged simulations therefore reflects broader coverage of the dynamical sequence required for long-lead ENSO prediction, rather than a larger number of similar ENSO events.

The concentration of effective information also extends to the spatial input domain. Using a differentiable selector based on the Concrete distribution[41], we identify regions that contribute most strongly to forecast skill (see Methods). Skill generally increases as more regions are retained, but high-importance regions consistently outperform low-importance regions under the same spatial budget (Extended Data Fig. 9a, d). At $q = 400$, the high-importance mask retains a substantial fraction of the baseline skill at short and medium lead times, whereas the equally sized low-importance mask loses skill much more rapidly. The selected regions are concentrated primarily in the tropical Indo-Pacific and equatorial Pacific, rather than being distributed uniformly across the global domain (Extended Data Fig. 9b, c). Their locations are consistent with established sources of ENSO predictability, including equatorial upper ocean heat content, tropical Indian Ocean influences and interactions across the Indo-Pacific basin[13,42–44]. The model and spatial experiments therefore point to the same principle. Expanding the training archive or input domain is useful when the added components provide complementary predictive information; adding weak or redundant components mainly increases data volume. Spatial selection may consequently reduce model dimensionality while retaining physically interpretable regions that can be further examined using regional observations and process diagnostics[1,37,43].

This distinction has broader implications for climate AI. Most explainability studies ask where a trained model finds useful predictors. Training data attribution addresses a more upstream question: which data allow the model to acquire those predictors in the first place[36,39,40]? This question becomes especially important when observations contain only a limited number of realizations and simulations are used to expand the training archive. A larger archive may improve prediction partly because it increases the probability of including simulations that preserve relevant dynamics. It does not follow that every additional simulation contributes equally. Although the present analysis focuses on ENSO, the same issue may arise in other seasonal prediction problems, rare high-impact events and climate phenomena that are sparsely sampled by observations. Our results therefore suggest a shift in training data design—from maximizing data volume to increasing the coverage of effective information, reducing redundancy and maintaining consistency with the observed prediction task. This is not an argument for smaller datasets by default. It is an argument for datasets whose additional samples contribute genuinely new and transferable information.

The present framework also opens several directions for further development. We attribute predictive knowledge at the level of individual climate simulations, treating each simulation as an integrated source of coupled ENSO variability. Extending the attribution to individual events, ensemble members, predictor variables and physical processes would reveal how effective information is organized within each simulation. Model selection and spatial selection are currently performed separately, although both indicate that prediction benefits from complementary rather than repeatedly sampled information. A joint framework could identify combinations of simulations, events, variables and regions that maximize the coverage of transferable ENSO information while minimizing redundancy. Our experiments infer this coverage from forecast performance, subset replacement tests and independent physical diagnostics. Explicit measures of information overlap and complementarity would develop this interpretation into a quantitative principle for training archive design. Climate AI systems could then be trained not simply on larger datasets, but on datasets assembled to represent the predictive dynamics of the observed climate system as completely and efficiently as possible.

# Methods

## Data sets and preprocessing

We use monthly SST and T300 from historical simulations of 21 simulations participating in the CMIP5. The model set follows that used by ref.[1] for deep-learning ENSO prediction. The CMIP5 records span 1861–2004 and constitute the simulation archive used to train the forecast network and to identify differences in ENSO-related predictive information among climate models.

Monthly SST and T300 from the Global Ocean Data Assimilation System (GODAS) are used for 1982–2017 as the observational reference[45]. GODAS serves two purposes in this study. First, it provides the observation-constrained prediction task used to attribute the contribution of individual CMIP5 simulations. Second, it is used to evaluate the forecast skill of networks retrained with the full archive and different simulation subsets. The Niño3.4 index, defined as the area-averaged SST anomaly over 5°S–5°N and 170°W–120°W, is used as the ENSO prediction target.

For the physical diagnostics, we additionally use monthly fields from the ECMWF Ocean Reanalysis System 5 (ORAS5) for 1958–2004[46,47]. This period is deliberately restricted to the interval shared with the CMIP5 historical simulations used for the physical analysis. The common analysis period ensures that the reanalysis estimates and the corresponding CMIP5 diagnostics sample the same historical climate interval, allowing differences in ENSO-related coupled processes among the simulations to be evaluated against a consistent reanalysis reference. ORAS5 is used for the process-based analyses, including the thermocline-feedback diagnostics within the Bjerknes stability framework.

Following ref.[1], the SST and T300 fields used by the neural network are regridded onto a regular $5° \times 5°$ grid over 0°–360°E and 55°S–60°N, yielding $72 \times 24$ grid points for each variable. The same spatial domain and preprocessing are applied to the CMIP5 and GODAS fields to maintain consistency between the simulated training archive and the observation-constrained prediction task. ORAS5 is used independently for the physical diagnostics and is processed according to the spatial definitions of the corresponding diagnostic quantities described below.

## ENSO forecast network

The forecast network follows the convolutional architecture described in ref.[1] and comprises three convolutional layers and two fully connected layers (as shown in Fig. 4a). Each convolutional layer uses 24 output channels, a $3 \times 3$ kernel, a stride of 1 and padding of 1. A $2 \times 2$ max-pooling operation follows each convolutional layer, and the hyperbolic tangent function (Tanh) is used for nonlinear activation.

The network is trained to forecast the Niño3.4 index for three consecutive target months using SST and T300 as input variables. To improve computational efficiency, we introduce a training strategy that differs from that used in ref.[1]. Instead of training individual models for each combination of lead month and target month, the lead month is incorporated as an explicit input variable, resulting in an input dimension of $72 \times 24 \times 7$. A single unified model is then trained to simultaneously predict multiple target months. This strategy reduces redundant model training and provides a consistent framework for subsequent attribution and spatial-selection analyses.

The model is optimized using the summed mean squared error (MSE) of the predicted Niño3.4 index. It is trained for 1,000 epochs on a single NVIDIA GeForce RTX 3090 Ti graphics processing unit (GPU) using the AdamW optimizer, with a batch size of 4,096 and a learning rate of $1 \times 10^{-4}$.

The forecast skill of the neural network is evaluated using the Pearson correlation coefficient:

$$\text{Corr} = \frac{\sum_{i=1}^{N}(p_i - \bar{p})(y_i - \bar{y})}{\sqrt{\sum_{i=1}^{N}((p_i - \bar{p}))^2} \cdot \sqrt{\sum_{i=1}^{N}((y_i - \bar{y}))^2}},$$

where $p$ and $y$ denote the predicted and the observed values, while $\bar{p}$ and $\bar{y}$ represent their means across all validation samples, and $N$ is the number of validation samples.

## Observation-constrained selection of ENSO simulations

We seek to identify a subset of CMIP5 simulations whose SST and T300 training samples provide information most relevant to ENSO prediction in the observed climate system. The overall observation-constrained selection framework is summarized in Fig. 4b.

Let $\mathcal{D} = \{d_i\}_{i=1}^{|\mathcal{D}|}$ denote the full set of CMIP5 simulations and $\mathcal{V}$ the GODAS reanalysis samples used to represent the observation-constrained prediction task. For each simulation $d_i$, we define its seasonally selected training gradient as $g_i = S\nabla_\theta \ell_i(\theta)$, where $\ell_i(\theta)$ is the training loss over samples from $d_i$ and $\theta$ denotes the forecast-network parameters. The corresponding GODAS gradient is $g_{\mathcal{V}} = S\nabla_\theta \mathcal{L}_{\mathcal{V}}(\theta)$, where $\mathcal{L}_{\mathcal{V}}(\theta)$ is the loss evaluated on GODAS. The binary operator $S$ retains gradient components corresponding to the MJJ, JJA and JAS target seasons, whose forecasts cross boreal spring.

For a candidate simulation subset $\mathcal{X} \subseteq \mathcal{D}$ containing at most $K$ simulations, we seek a weighted combination of CMIP5 gradients $(\mathcal{D}^*, \mathbf{w}^*)$ that best approximates the GODAS gradient:

$$(\mathcal{D}^*, \mathbf{w}^*) = \underset{\mathcal{X} \subseteq \mathcal{D},\, |\mathcal{X}| \le K,\, \mathbf{w} \ge 0}{\operatorname{argmin}} \left\| \sum_{d_i \in \mathcal{X}} w_i \, g_i - g_{\mathcal{V}} \right\|_2^2 + \lambda \|\mathbf{w}\|_2^2,$$

where $\mathbf{w} = \{w_i\}_{i=1}^{|\mathcal{X}|}$ denotes the non-negative weights assigned to the simulations in $\mathcal{X}$. The first term measures the mismatch between the training gradient represented by the selected simulations and the gradient of the observation-based prediction task. Simulations that contribute gradients aligned with $\mathcal{V}$ are therefore preferentially retained.

This cardinality-constrained subset-selection problem is nondeterministic polynomial-time hard (NP-hard). We approximate its solution using Orthogonal Matching Pursuit (OMP)[48], which constructs the subset sequentially. We initialize the active set as $\mathcal{D}_0 = \emptyset$, and the residual as $r_0 = g_{\mathcal{V}}$. At iteration $k$, the simulation $d_{i_k}$ whose gradient is most aligned with the current residual is selected as:

$$i_k = \underset{d_i \notin \mathcal{D}_{k-1}}{\operatorname{argmax}} \frac{\langle g_i, r_{k-1} \rangle}{\|g_i\|_2^2}.$$

The selected simulation is then added to the active set, $\mathcal{D}_k = \mathcal{D}_{k-1} \cup \{d_{i_k}\}$. The non-negative weights $\mathbf{w}^{(k)}$ of all simulations in $\mathcal{D}_k$ are then jointly re-estimated using the same regularized gradient-matching objective restricted to the active set:

$$\mathbf{w}^{(k)} = \underset{\mathbf{w} \geq 0}{\operatorname{argmin}} \|G_k \mathbf{w} - g_{\mathcal{V}}\|_2^2 + \lambda \|\mathbf{w}\|_2^2,$$

where $G_k = [g_1^{(k)}, g_2^{(k)}, \ldots, g_{|\mathcal{D}_k|}^{(k)}]$ is the matrix formed by the gradients of simulations in $\mathcal{D}_k$, and the residual $r_k$ is updated as the difference between $g_{\mathcal{V}}$ and the resulting weighted gradient:

$$r_k = g_{\mathcal{V}} - G_k \mathbf{w}^{(k)}.$$

Repeating this procedure produces nested subsets of increasing size and hence a ranking of the CMIP5 simulations. For a selected subset size $K$, the final observation-constrained subset is defined as $\mathcal{D}^* = \mathcal{D}_K$.

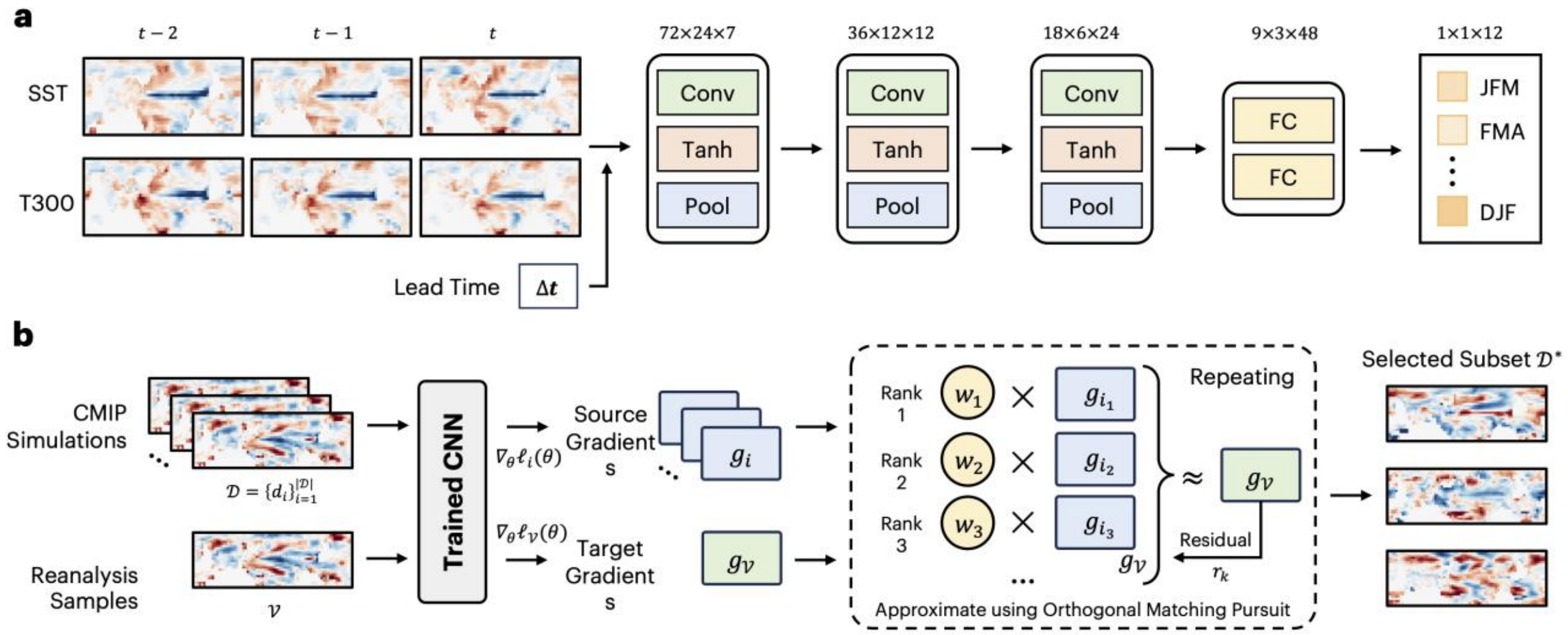

**Fig. 4 | Observation-constrained selection identifies effective simulations for ENSO prediction.** (a) Architecture of the ENSO forecast network using SST, T300 and forecast lead time to predict the Niño3.4 index for 12 target seasons. **(b)** Gradients from individual CMIP5 simulations are iteratively selected and weighted using Orthogonal Matching Pursuit to approximate the GODAS target gradient, producing a ranked subset of high-contribution simulations.

Once an observation-constrained subset $\mathcal{D}^*$ has been identified, its predictive value is evaluated by training a new ENSO forecast network from scratch using only the selected simulations. The retrained network is evaluated on GODAS and compared with the full-archive baseline trained on all 21 CMIP5 models. If a small selected subset retains the forecast skill of the full archive, particularly for MJJ, JJA and JAS target seasons whose forecasts cross boreal spring, this indicates that the subset contains a substantial fraction of the forecast-relevant information available in the full archive. Retraining from scratch ensures that subset performance is evaluated independently rather than inferred solely from the gradients of the baseline network.

## Fidelity of coupled ENSO precursor dynamics

We next test whether the selected simulations retain precursor structures associated with the coupled development of ENSO. We compare the high-contribution subset with an equally sized low-contribution subset in the gradient-matching ranking. We compute lagged regressions of SST and T300 anomalies onto the target Niño3.4 index for the high- and low-contribution groups. Because these diagnostics are not part of the gradient-matching objective, they provide an independent physical check on the ranking. The selected simulations are considered physically credible if they preserve a more coherent progression from subsurface T300 anomalies, through equatorial Pacific adjustment, to later central-eastern Pacific SST development. This progression is consistent with coupled ocean memory and recharge–discharge dynamics. The diagnostic does not establish causality, but tests whether observation-aligned training gradients retain physically recognizable ENSO precursor signals. The statistical significance of the lagged regressions is assessed by bootstrap resampling.

## Thermocline feedback diagnosis

Following the Bjerknes stability framework of ref.[49], we diagnose the thermocline feedback and its associated atmosphere–ocean response sensitivities to examine differences in ENSO coupling among the selected climate simulations. The Bjerknes stability index decomposes the linear growth of ENSO into contributions from several coupled processes, among which the thermocline feedback represents an important positive feedback associated with the response of the equatorial thermocline to surface wind forcing and the subsequent influence of thermocline variations on subsurface temperature.

Thermocline depth anomalies are averaged separately over the eastern equatorial Pacific (155°–80°W, 5°S–5°N) and western equatorial Pacific (120°E–155°W, 5°S–5°N), and are denoted by $h_E$ and $h_W$, respectively. The zonal wind stress anomaly, $\tau_x$, is averaged over the central equatorial Pacific (160°E–130°W, 5°S–5°N). Over the Niño3 region (150°–90°W, 5°S–5°N), $T_E$ denotes the mixed layer temperature anomaly defined over the upper 50 m, $T_{\text{sub}}$ denotes the subsurface temperature anomaly at 75 m, and $\overline{w}$ denotes the mean vertical velocity in the mixed layer.

The thermocline feedback, TH, is expressed as:

$$TH = \mu_a \beta_h a_h \frac{\overline{w}}{H_m},$$

where $H_m$ denotes the mixed layer depth. The three response sensitivity coefficients are estimated from the following linear relationships:

$$\tau_x = \mu_a T_E + \varepsilon_1,$$

$$h_E - h_W = \beta_h \tau_x + \varepsilon_2,$$

$$T_{\text{sub}} = a_h h_E + \varepsilon_3.$$

Here, $\mu_a$ measures the response of equatorial zonal wind stress to mixed layer temperature anomalies, $\beta_h$ measures the response of the zonal thermocline slope across the equatorial Pacific to zonal wind stress anomalies, and $a_h$ measures the sensitivity of subsurface temperature to thermocline depth anomalies in the eastern equatorial Pacific. The terms $\varepsilon_1$, $\varepsilon_2$ and $\varepsilon_3$ denote the corresponding regression residuals. All response coefficients are estimated using ordinary least squares regression. This formulation follows the response sensitivity decomposition underlying the thermocline feedback in the Bjerknes stability framework.

Previous analyses show that differences in thermocline feedback among coupled climate models are closely associated with differences in these response sensitivities. CMIP5 analyses link the intermodel spread of ENSO stability and thermocline feedback to differences in atmosphere–ocean coupling and thermocline responses, while subsequent studies identify $\mu_a$ and $\beta_h$ as particularly important contributors to variations in TH. In seasonal hindcasts, for example, the thermocline slope response $\beta_h$ and atmospheric response $\mu_a$ are strongly associated with changes in thermocline feedback[50–52]. We therefore compare $\mu_a$, $\beta_h$ and $a_h$ between the high-contribution and low-contribution simulation subsets. This comparison identifies which component of the thermocline feedback primarily distinguishes simulations that retain effective information for ENSO prediction. We further quantify their combined response sensitivity using the diagnostic index $TH^* = \mu_a \beta_h a_h$. Because consistently processed vertical-velocity fields are not obtained for all selected simulations (i.g. CCSM4), $TH^*$ represents the response-sensitivity component of thermocline feedback rather than the full dimensional thermocline-feedback rate.

## Comparison with model-subset baselines

To determine whether skill retention is specific to the selected simulations rather than an artifact of subset size, stochastic optimization or arbitrary model choice, we construct baselines around the high-contribution subset size $K = 3$. The ranked subsets First3, First4 and First5 contain the first three, four and five simulations, respectively; Last18 contains all simulations outside First3. Random3, Random6 and Random9 contain 3, 6 and 9 randomly sampled simulations, respectively. Each ranked and random subset network is retrained six times using the same architecture and optimization settings. These controls test whether the algorithm identifies transferable, forecast-relevant subsets rather than producing an apparent advantage through differences in subset size or a particular subset realization.

## Spatial selection of forecast-relevant regions

Spatial selection is performed using the three high-contribution CMIP5 simulations identified above. We aim to identify a compact set of ocean grid cells that retains the information most relevant to ENSO prediction. Candidate locations are restricted to the 1,358 valid ocean grid cells defined by the GODAS ocean mask. A global spatial importance map is learned from the training data, assigning each grid cell a score according to its contribution to Niño3.4 forecast performance, following ref.[53]. For a prescribed spatial budget $q$, grid cells are ranked by these scores and the $q$ most informative locations are retained. The same spatial mask is applied to all samples and input variables, so the selected regions represent common forecast-relevant spatial information rather than sample-specific features.

We repeat the selection for spatial budgets $q$ ranging from 100 to 1,000 and across multiple random seeds. Selection scores are averaged across runs to obtain robust rankings of the ocean grid cells. Based on these rankings, we construct Top-$q$ masks containing the most forecast-relevant locations and Bottom-$q$ masks containing the least relevant locations. Forecast models are then trained independently using each fixed mask and evaluated on GODAS across lead times. This comparison is used to assess how forecast skill changes with the amount and relevance of retained spatial information.

## Data availability

All data related to this paper can be downloaded as follows: The CMIP5 dataset is available at https://esgf-node.llnl.gov/projects/cmip5/. The GODAS dataset is available at https://www.psl.noaa.gov/data/gridded/data.godas.html. The ORAS5 data are available at https://cds.climate.copernicus.eu/datasets/reanalysis-oras5.

## Code availability

Code for the main results is available at https://zenodo.org/records/22053843.

## Author Contributions

W.W. and X.C. conceived the research idea and designed the study. J.W., Y.C. and C.Y. developed the neural network, conducted the experiments, and prepared the initial draft. J.W., Y.C. and W.X. analyzed the data and interpreted the results. W.W., X.C. and Y.Y. provided critical revisions and refined the technical presentation of the manuscript. W.W. and X.C. supervised the project. All authors reviewed and approved the final manuscript.

## Competing Interests

The authors declare no competing financial or non-financial interests.

# Extended Data

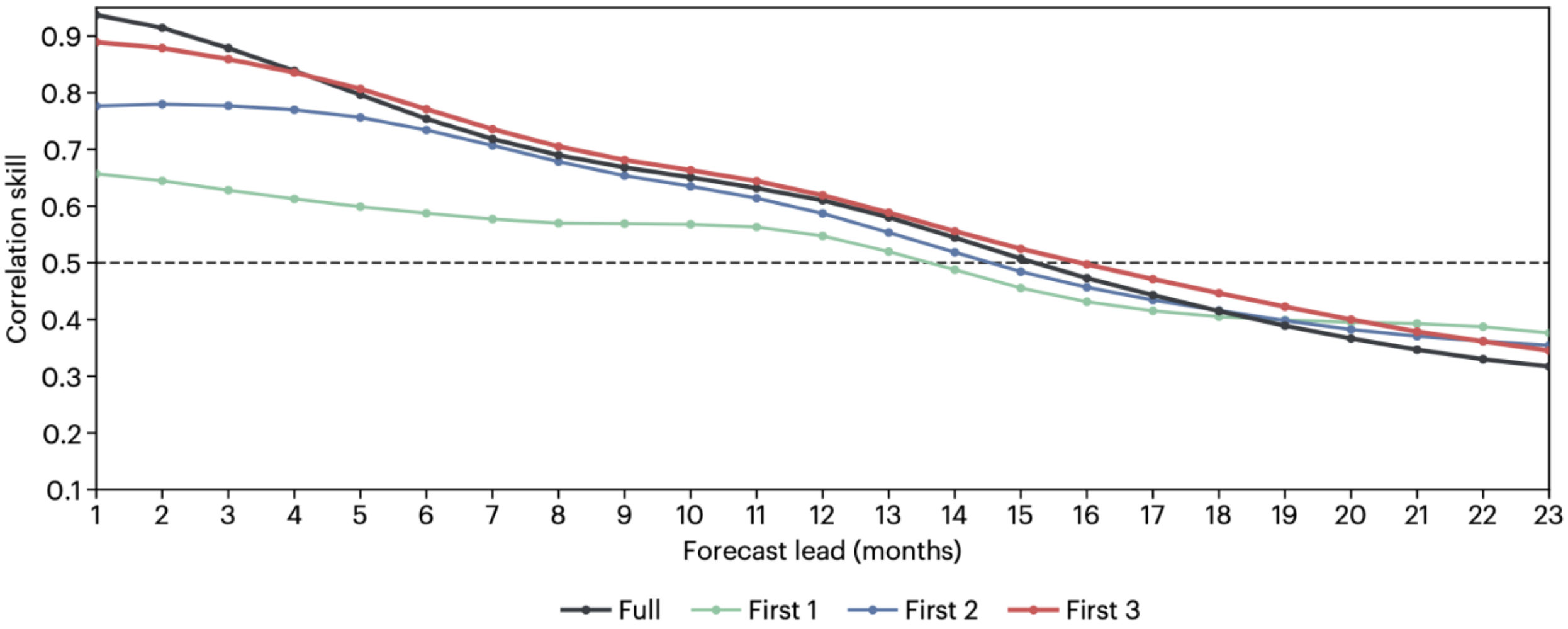

**Extended Data Fig. 1 | Forecast skill retained as high-contribution simulations are added in ranked order.** Mean correlation skill across all target seasons as a function of forecast lead for the full 21-simulation archive and the First1, First2 and First3 ranked subsets. The dashed horizontal line marks a correlation of 0.5.

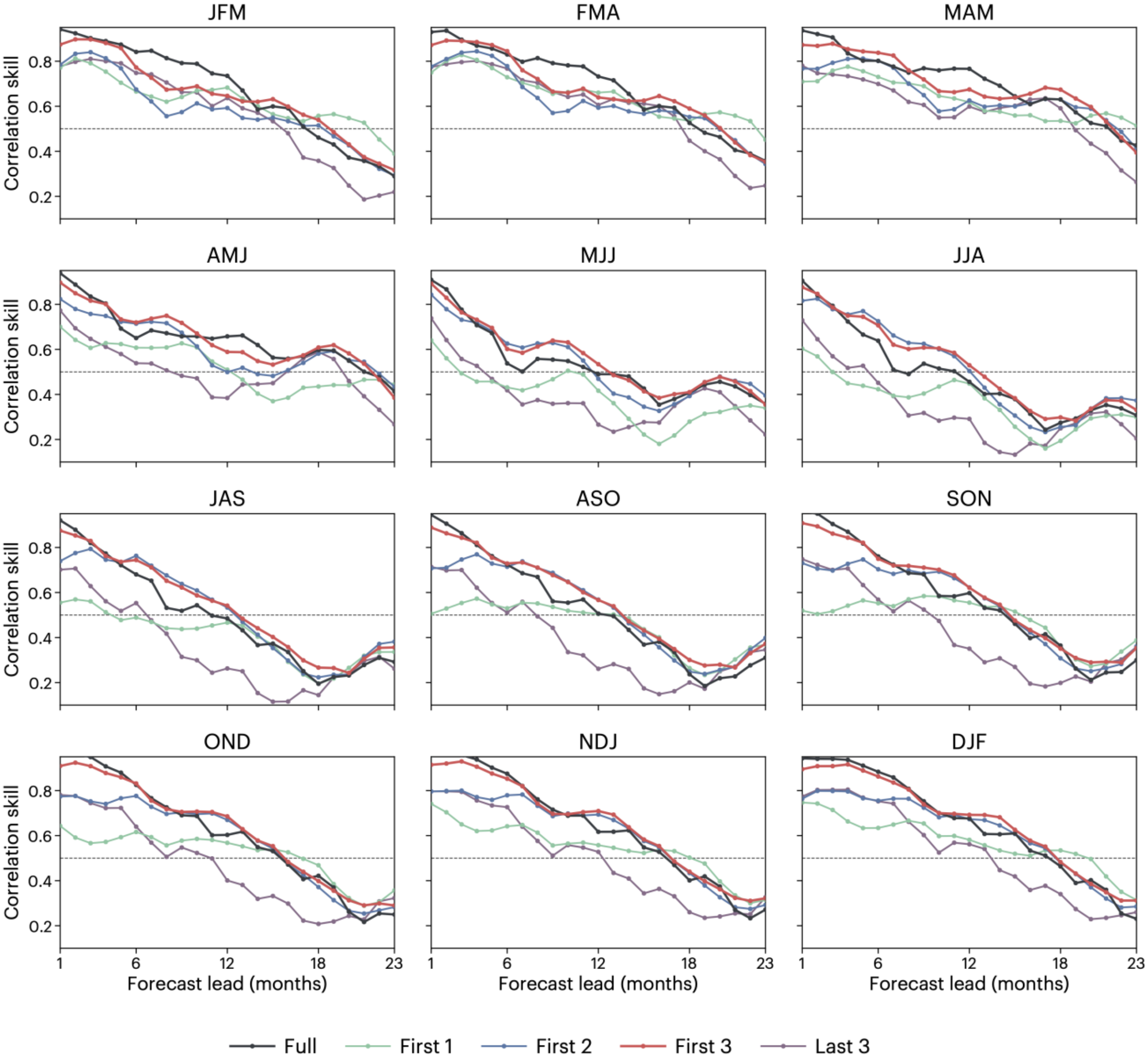

**Extended Data Fig. 2 | Target-season dependence of skill retained by ranked simulation subsets.** Correlation skill as a function of forecast lead for 12 consecutive three-month target seasons from January–March (JFM) to December–February (DJF) for the full archive, the First1, First2 and First3 ranked subsets, and the Bottom3 low-contribution subset. The dashed horizontal line marks a correlation of 0.5.

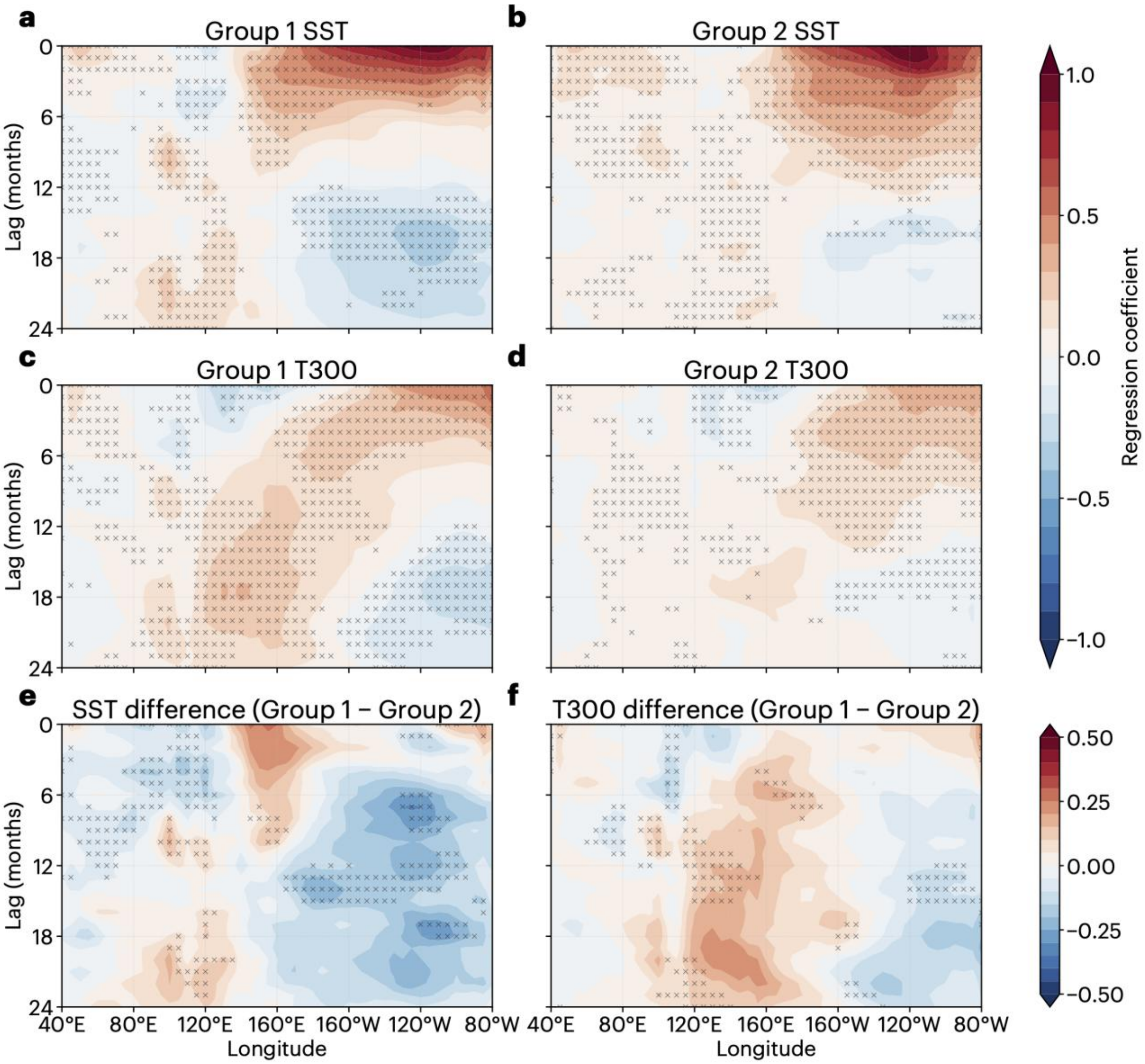

**Extended Data Fig. 3 | Lagged SST and T300 regressions for the JJA target season. a–d,** Lagged regressions of SST **(a, b)** and T300 **(c, d)** onto the target Niño3.4 index for the three high-contribution simulations (Group 1; **a, c**) and the three low-contribution simulations (Group 2; **b, d**). **e, f,** Group 1 minus Group 2 differences for SST **(e)** and T300 **(f)**. Positive lag denotes the number of months before the JJA target season. Black crosses denote regression coefficients with $p < 0.05$.

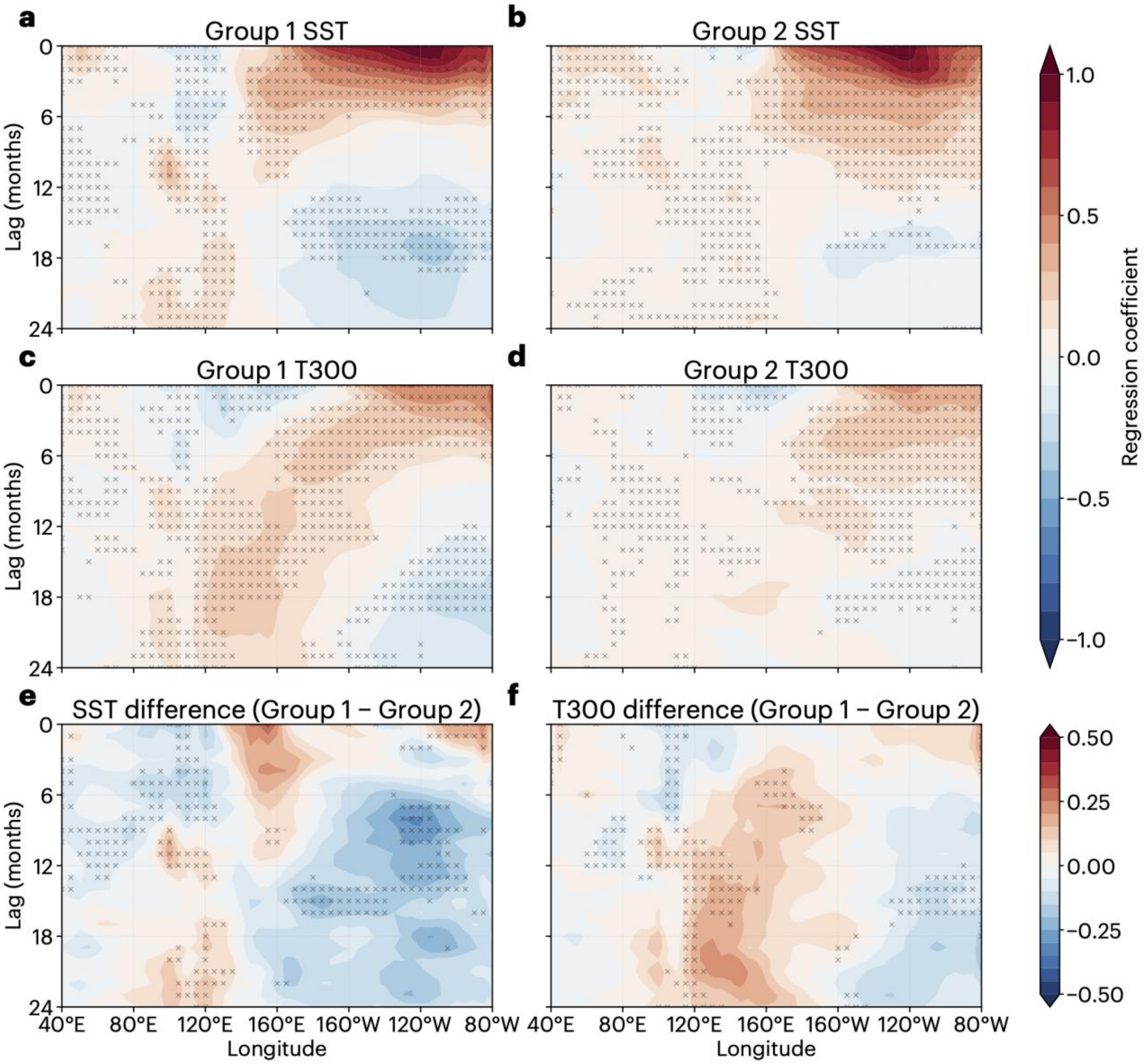

**Extended Data Fig. 4 | Lagged SST and T300 regressions for the JAS target season. a–d,** Lagged regressions of SST **(a, b)** and T300 **(c, d)** onto the target Niño3.4 index for the three high-contribution simulations (Group 1; **a, c**) and the three low-contribution simulations (Group 2; **b, d**). **e, f,** Group 1 minus Group 2 differences for SST **(e)** and T300 **(f)**. Positive lag denotes the number of months before the JAS target season. Black crosses denote regression coefficients with $p < 0.05$.

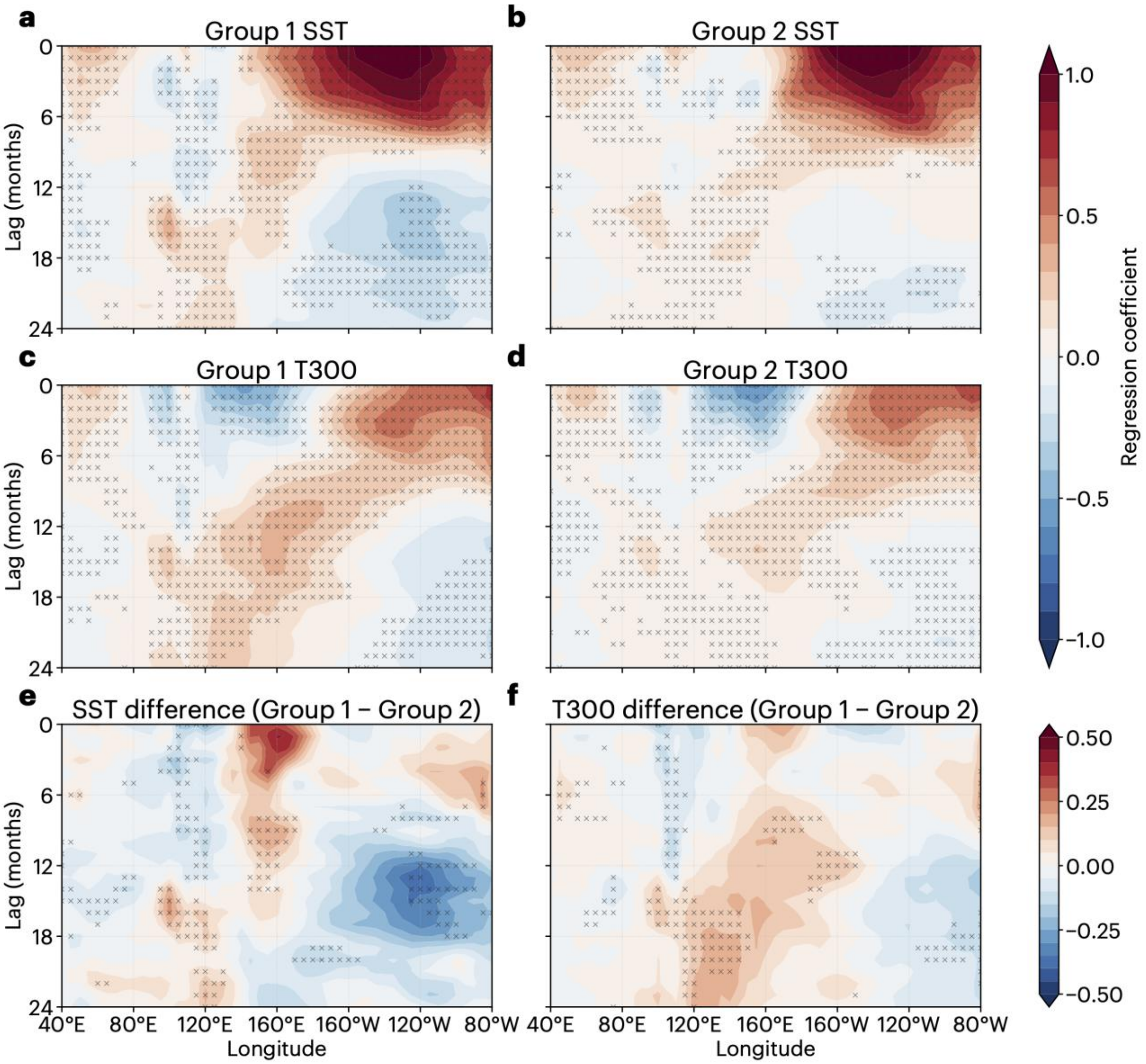

**Extended Data Fig. 5 | Lagged SST and T300 regressions for the DJF target season. a–d,** Lagged regressions of SST **(a, b)** and T300 **(c, d)** onto the target Niño3.4 index for the three high-contribution simulations (Group 1; **a, c**) and the three low-contribution simulations (Group 2; **b, d**). **e, f,** Group 1 minus Group 2 differences for SST **(e)** and T300 **(f)**. Positive lag denotes the number of months before the DJF target season. Black crosses denote regression coefficients with $p < 0.05$.

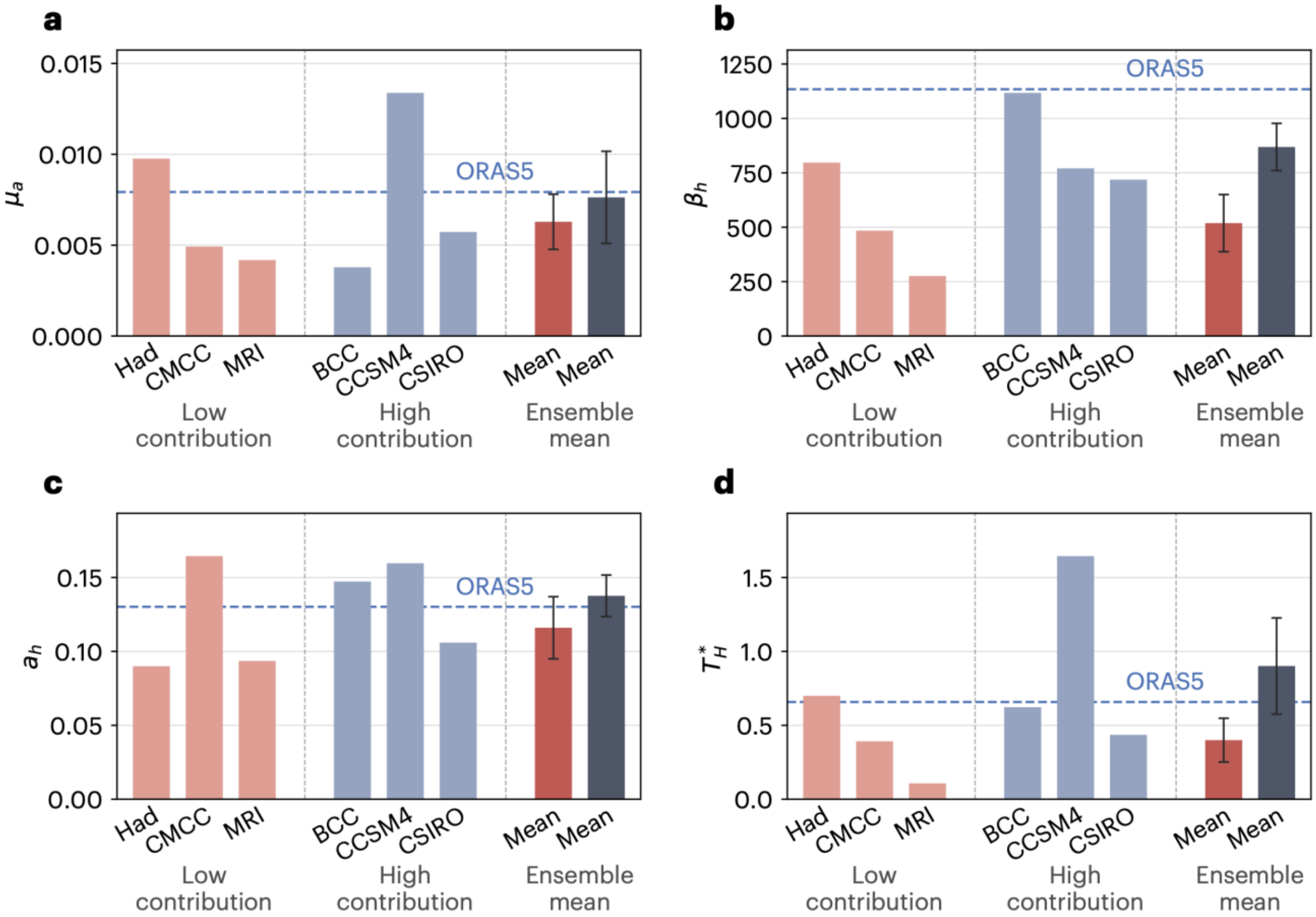

**Extended Data Fig. 6 | Bjerknes feedback diagnostics for simulations with all required ocean and atmosphere variables. a–d,** The four diagnosed feedback parameters for the low-contribution set (HadCM3, CMCC-CM and MRI-CGCM3), the high-contribution set (BCC-CSM1.1-m, CCSM4 and CSIRO-Mk3-6-0), and their group means. The blue dashed line shows the Ocean Reanalysis System 5 (ORAS5) estimate. Error bars on the group means show 0.5 standard deviations across the three simulations in each group. Note that the $TH^* = \mu_a \beta_h a_h$, more details see Methods.

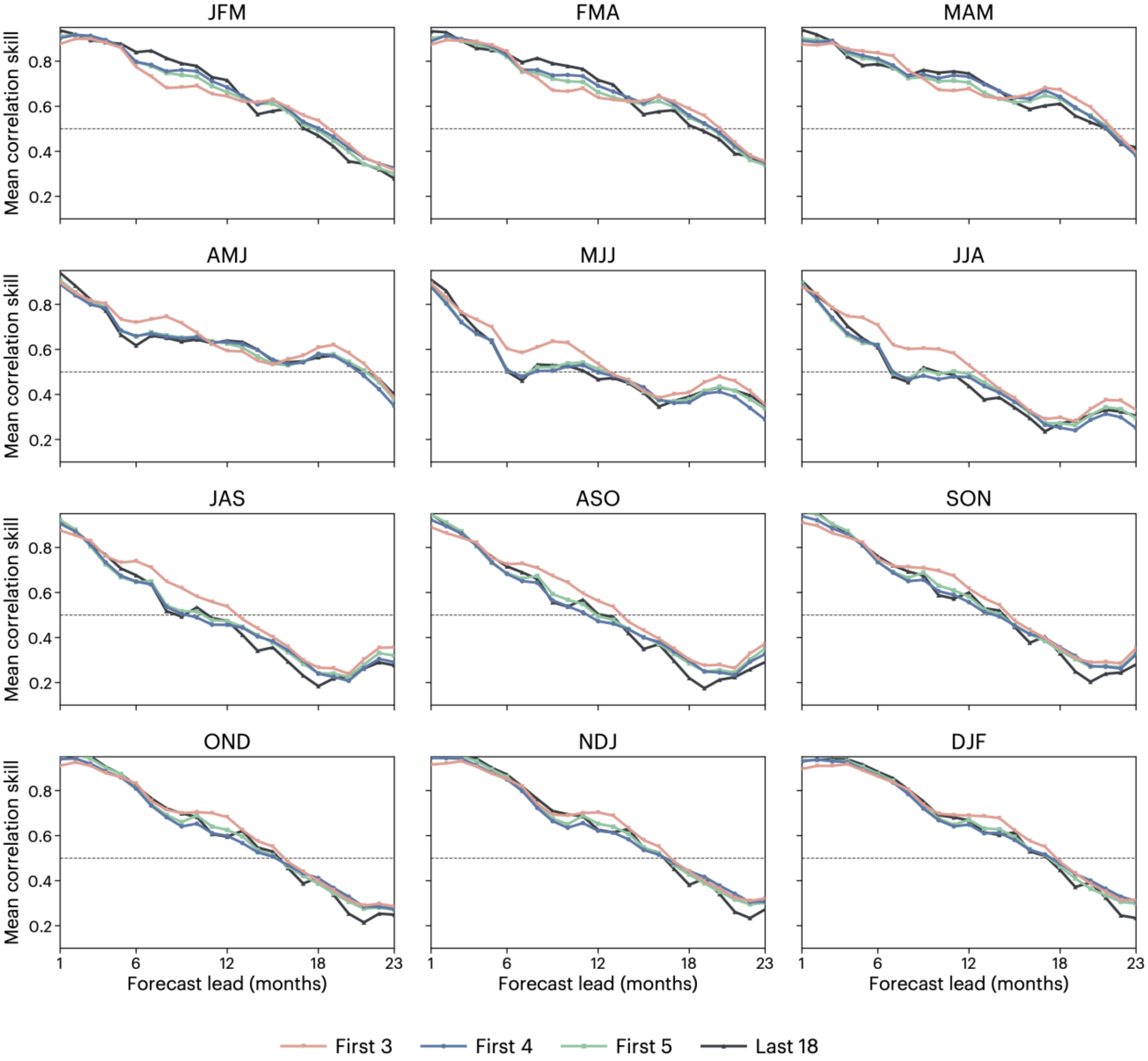

**Extended Data Fig. 7 | Target-season dependence of ranked-subset forecast skill.** Mean correlation skill as a function of forecast lead for 12 consecutive three-month target seasons from January–March (JFM) to December–February (DJF) for the First3, First4, First5 and Last18 subsets. Lines show the mean across repeated training experiments, and shaded bands summarize across-run variability.

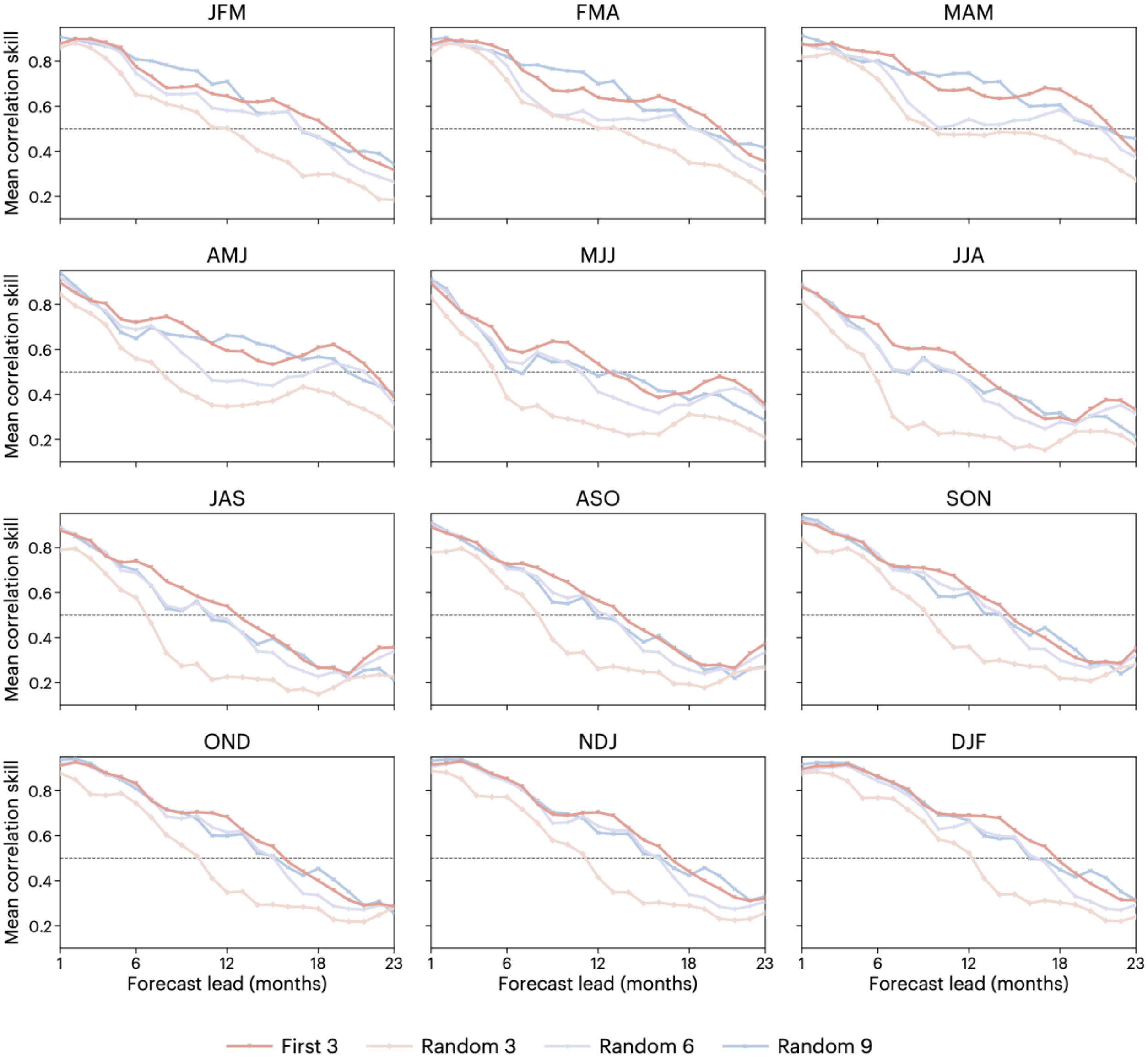

**Extended Data Fig. 8 | Target-season dependence of forecast skill for ranked and random subsets.** Mean correlation skill as a function of forecast lead for 12 consecutive three-month target seasons from January–March (JFM) to December–February (DJF) for First3, Random3, Random6 and Random9. Lines show the mean across repeated training experiments, and shaded bands summarize across-run variability.

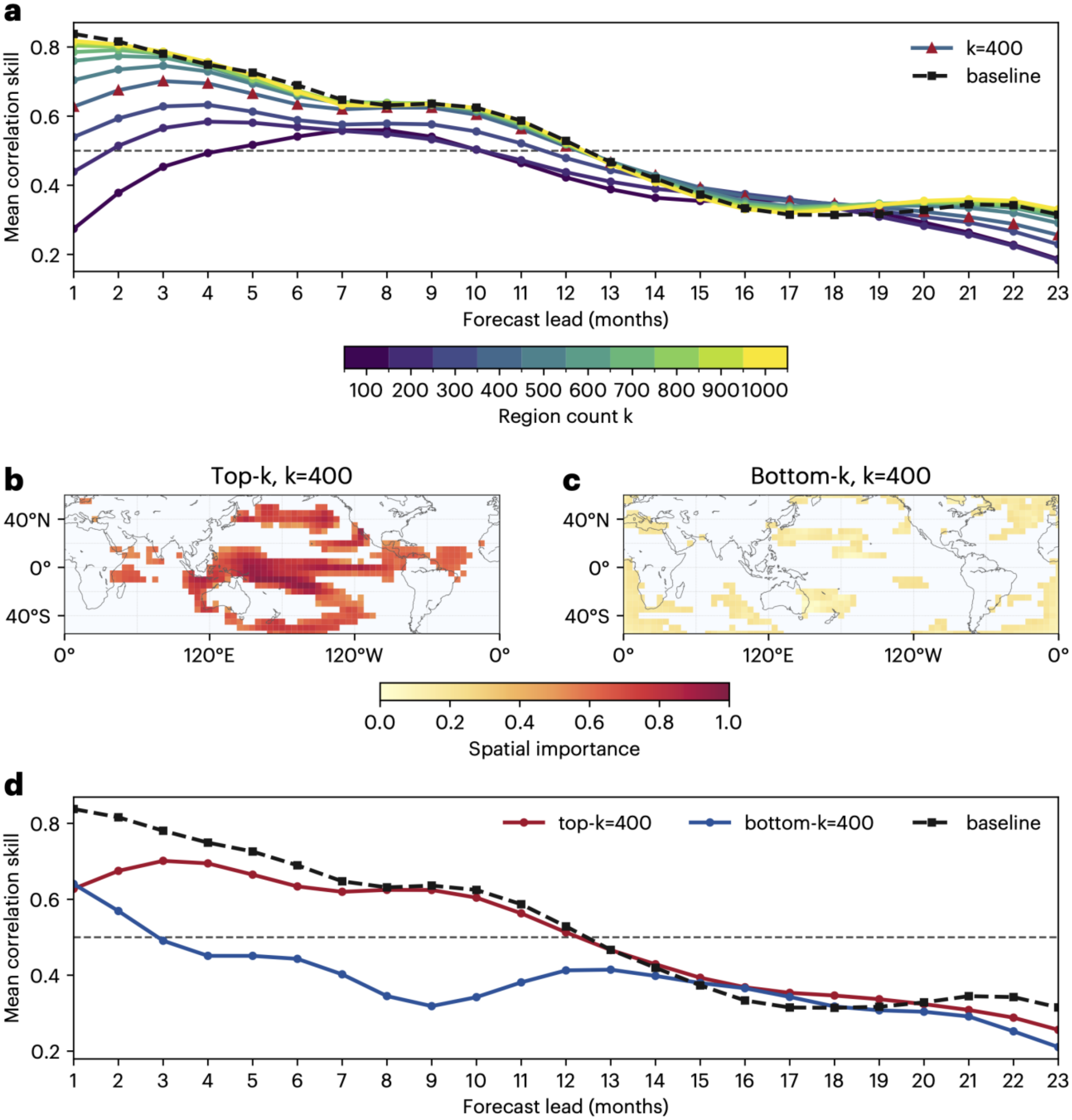

**Extended Data Fig. 9 | Spatial selection concentrates ENSO forecast information in a limited set of regions.** **a,** Mean correlation skill as a function of forecast lead for masks retaining different grid cells $q$; the dashed black curve shows the full-input baseline, and the dashed horizontal line marks a correlation of 0.5. **b, c,** Spatial importance of the Top-$q$ **(b)** and Bottom-$q$ **(c)** regions for $q=400$. Colours show normalized spatial importance. **d,** Mean correlation skill for the Top-$q$ and Bottom-$q$ masks at $q=400$ compared with the full-input baseline; the dashed horizontal line marks a correlation of 0.5.